\documentclass[12pt]{amsart}

\usepackage{amssymb}
\usepackage{amscd}

\title{Permutation decoding of algebraic geometry codes from Galois points}

\author{Satoru Fukasawa}

\address{Faculty of Science, Yamagata University, Kojirakawa-machi 1-4-12, Yamagata 990-8560, Japan} 
\email{s.fukasawa@sci.kj.yamagata-u.ac.jp}

\thanks{The author was partially supported by JSPS KAKENHI Grant Numbers JP22K03223 and JP26K06718.}

\newtheorem{theorem}{Theorem}
\newtheorem{proposition}{Proposition}

\newtheorem*{fact}{Fact} 
\newtheorem*{lemma}{Lemma}
\newtheorem*{question}{Question}

\theoremstyle{definition}
\newtheorem{remark}{Remark}
\newtheorem*{example}{Example}

\begin{document}
\begin{abstract} 
This paper investigates permutation decoding for certain families of algebraic geometry codes arising from Galois points. 
Generalizing the results on Hermitian codes by Lichtenwalner, L\'{o}pez, Matthews, and Seneviratne according to the geometry of Galois points, this paper describes permutation decoding sets for several multi-point AG codes. 
In addition, an automrphism group of a code from the Dickson--Guralnick--Zieve curve presented in this paper does not come from a well-known criterion by Stichthenoth.  
\end{abstract}

\maketitle 

\section{Introduction} 

Algebraic geometry codes from outer Galois points were introduced in \cite{fukasawa3}, based on the well-known automorphism criterion for AG codes \cite[Proposition 2.3 (i)]{stichtenoth1}, \cite[Proposition 8.2.3 (a)]{stichtenoth2} (see \cite{fukasawa1, fukasawa2, miura-yoshihara, yoshihara} for the definition of a Galois point). 
There are several versions. 
In this paper, the following version is used. 

\begin{fact}  
Let $\varphi: X \rightarrow \mathbb{P}^2$ be a morphism such that $\varphi$ is birational map onto the image $\varphi(X)$. 
Assume that $P_1, \ldots, P_r$ are outer Galois points for $\varphi(X)$ on an $\mathbb{F}_q$-line $\ell$. 
 Let $D=\varphi^*\ell$, let $D=e D_0=e \sum_{Q \in {\rm supp}(D)} Q$, and let $G_{P_i}$ is the Galois group of $P_i$ for $i=1, \ldots, r$.  
If $Q' \in X(\mathbb{F}_q)$, $Q' \not\in {\rm supp}(D)$, $\#S > \deg D$ and $m < e \times \#S/\deg D$, where $S$ is the orbit of $Q'$ under the group $\langle G_{P_1}, \ldots, G_{P_r}\rangle$, then we have the following.  
\begin{itemize}
\item[(1)] The evaluation map 
$$ \Phi: \mathcal{L}(m D_0) \rightarrow \bigoplus_{R \in S} \mathbb{F}_q \cdot R; \ f \mapsto (f(R))_{R \in S}$$
is injective, and the minimum distance of the code $\Phi(\mathcal{L}(m D_0))$ is at least $\#S-m \times \deg D/e$. 
\item[(2)] There exists an injective homomorphism 
$$ \langle G_{P_1}, \ldots, G_{P_r} \rangle \hookrightarrow {\rm Aut}(\Phi(\mathcal{L}(m D_0))).  $$
\end{itemize} 
\end{fact} 

\begin{remark} 
\begin{itemize}
\item[(1)] The condition (d'') in \cite[Theorem 2]{fukasawa3} should include the additional assumption that  $\#S >|G_1|$. 
\item[(2)] The inclusion (2) in Fact can be extended to any automorphism group $H \subset {\rm Aut}_{\mathbb{F}_q}(X)$ such that $H \supset \langle G_{P_1}, \ldots, G_{P_r} \rangle$, $H$ acts on $D$ over $\overline{\mathbb{F}}_q$, and $H \cdot Q'=S$. 
\end{itemize}
\end{remark}

In this paper, we consider the following situation: 
\begin{itemize}
\item{} There exist outer Galois points $P_1, \ldots, P_r \in \mathbb{P}^2$  on the line $Z=0$;  
\item{} Let $G_0:=\{G_{P_1}, \ldots, G_{P_r}\}$;  
\item{} Let $S_i$ be the set of all ramification points of $\pi_{P_i}$ such that $|G_{P_j}(Q'')| < |G_{P_i}(Q'')|$ for any $j \ne i$ and any $Q'' \in S_i$; 
\item{} $S=\langle G_0 \rangle \cdot Q'=\bigcup_i S_i$; 
\item{} There exist points $Q_1 \in S_1, \ldots, Q_{r-1} \in S_{r-1}$ such that information positions are contained in the set $S \setminus (S_r \cup \{Q_1, \ldots, Q_{r-1}\})$.  
\end{itemize} 
Permutation decoding of Hermitian codes has been investigated by Lichtenwalner, L\'{o}pez, Matthews, and Seneviratne  in \cite{llms}. 
According to a result by Homma \cite{homma}, Hermitian curves $y^q+y=x^{q+1}$ have many outer Galois points; there exist $q^2$ outer Galois points on the line $Z=0$. 
This paper explains permutation decoding of Hermitian codes in terms of the geometry of Galois points.  
As a generalization of \cite[Proposition 3.10]{llms}, this paper proves the following theorem. 

\begin{theorem} \label{decoding} 
Assume that a subgroup $H \subset \langle G_0 \rangle$ acts transitively on the set $G_0$ via $G_{P_i} \mapsto \alpha G_{P_i} \alpha^{-1}$ for any $\alpha \in H$, and that the action of a subgroup $K \subset H$ on $G_0$ is trivial and that of $K$ on $S_i$ is transitive for any $i$. 
Then the set $H \setminus K$ is a $2$-PD set of size $|H|-|K|$. 
\end{theorem}

The relation between Theorem \ref{decoding} and \cite[Proposition 3.10]{llms} is explained in Section 2. 
In Section 3, Theorem \ref{decoding} is applied to several multi-point AG codes. 
In addition, it is stated as Theorem \ref{dgz curve} that an automrphism group of a code from the Dickson--Guralnick--Zieve curve presented in this paper does not come from the injectivity part of Stichtenoth's criterion \cite[Proposition 2.3(ii)]{stichtenoth1}, \cite[Proposition 8.2.3 (b)]{stichtenoth2}.

\section{Proof and Hermitian codes} 

We only consider error patterns that are not only contained in $S_r$. 

\begin{proof}[Proof of Theorem \ref{decoding}] 
Let $R_1, R_2 \in S$. 
Assume that $S_i \ni R_1$ with $i \ne r$.  
Since $H$ acts on $G_0$ transitively, it follows that there exists $\alpha \in H \setminus K$ such that $\alpha G_{P_i} \alpha^{-1}=G_r$. 
This implies that $\alpha(R_1) \in S_r$. 
Then $\alpha(R_2) \in S_j$ for some $j$. 
Since $K$ acts on $S_j$ transitively, it follows that if $j \ne r$, then there exists $\beta \in K$ sucht that $\beta\alpha(R_2)=Q_{j}$. 
Then $\beta\alpha(R_1) \in S_r$. 
Therefore, $\beta\alpha(R_1), \beta\alpha(R_2)$ are contained in check positions. 
It follows that $\beta\alpha \in H$. 
It is easily proved that $\beta\alpha \not\in K$, because the action of $\beta\alpha$ on $G_0$ is nontrivial.  
\end{proof}

Hereafter in this section, we consider the Hermitina curve $\mathcal{H}$, which is defined by 
$$ y^q+y=x^{q+1}. $$ 
Let $P_\infty:=(0:1:0)$. 
According to Homma's result \cite{homma}, the set of all outer Galois points coincides with $(\mathbb{P}^2 \setminus \mathcal{H})(\mathbb{F}_{q^2})$. 
In particular, the set 
$$ \Delta:=\{ P_{\gamma}:=(1: \gamma :0) \ | \  \gamma \in \mathbb{F}_{q^2}\} $$
consists of all outer Galois points on the line $Z=0$, namely, $r=q^2$ in the setting of Theorem \ref{decoding}.
Since the full automorphism group ${\rm Aut}(\mathcal{H})$ of $\mathcal{H}$ is linear, we can identify $\Delta$ with $G_0$. 
The Galois groups $G_{P_\gamma}$ are cyclic groups of order $q+1$. 
Let $\zeta$ be a primitive $(q+1)$-th root of unity. 
A generator $\varphi_\gamma$ of $G_{P_\gamma}$ is represented by 
$$ 
A_{\varphi_\gamma}=
\left(\begin{array}{ccc}
\zeta & 0  & (1-\zeta)\gamma^q \\
\gamma(\zeta-1) & 1 & (1-\zeta)\gamma^{q+1} \\
0 & 0 & 1
\end{array}
\right). 
$$
It is known that the order of the stabilizer subgroup ${\rm Aut}(\mathcal{H})(P_\infty)$ is $q^3(q^2-1)$ (see, for example, \cite[Theorem A.10]{hkt}). 
Let $H$ be the Sylow $p$-group, which is of order $q^3$. 
The group $H$ contains the subgroup 
$$ 
K:=\{(X:Y:Z) \mapsto (X: Y+\delta Z: Z) \ | \ \delta^q+\delta=0\}, 
$$
of  which the elements fix all points on the line $Z=0$.  
Then $K$ is a normal subgroup of $H$. 
We prove that the groups $H, K$ are contained in $\langle G_0 \rangle$. 

\begin{lemma}
The group $\langle G_0 \rangle$ contains the Sylow $p$-group $H$.  
\end{lemma} 

\begin{proof}
If we take $\gamma'=-\zeta \gamma$, then 
$$ 
A_{\varphi_\gamma}A_{\varphi_{\gamma'}}A_{\varphi_0}^{-2}=
\left(\begin{array}{ccc}
1 & 0  & 0\\
0 & 1 & (\zeta^q-\zeta)\gamma^{q+1} \\
0 & 0 & 1
\end{array}
\right)
$$
This implies that $K \subset \langle G_0 \rangle$. 
Note that
$$ 
A_{\varphi_\gamma}A_{\varphi_0}^q=
\left(\begin{array}{ccc}
1 & 0  & (1-\zeta)\gamma^q \\
\gamma(\zeta-1)\zeta^q & 1 & (1-\zeta)\gamma^{q+1} \\
0 & 0 & 1
\end{array}
\right). 
$$
Since $\varphi_\gamma\circ \varphi_{0}^q$ is not identity on the line $Z=0$ and $|H/K|=q^2$, it follows that
$$ 
H=\bigcup_{\gamma \in \mathbb{F}_{q^2}} (\varphi_{\gamma}\circ\varphi_0^q) K.
$$
It is proved that $H \subset \langle G_0 \rangle$. 
\end{proof} 

In the setting of Theorem \ref{decoding}, $r=q^2$. 
In the paper \cite{llms}, with \cite{lsh} being referred, information positions and check positions are represented by orbits under a cyclic group of order $q^2-1$. 
Check positions $S_r$ are represented by the set $O_{q+1} \cup O_{q+2}$ in \cite{llms}. 
Check positions $Q_1, \ldots, Q_{q^2-1}$ are taken as points in the orbit $O_q$ in \cite{llms}. 
It is known that information positions are contained in $S \setminus (S_r \cup \{Q_1, \ldots, Q_{r-1}\})$ for one-point codes investigated in \cite{llms}. 
Then, groups $H$ and $K$ satisfy conditions in Theorem \ref{decoding}. 
Therefore, Theorem \ref{decoding} recovers \cite[Proposition 3.10]{llms}. 

\begin{remark}
The result \cite[Theorem 3.5]{llms} is also reproved by our method. 
Let $T$ be a complete set of coset representatives for $H/K$. 
The set $T \setminus \{t \in K\}$  forms a partial $q$-PD set of size $q^2-1$ for burst errors impacting positions indexed by $\mathcal{P}_a=\{(a:y:1) \in \mathcal{H} \ | \ y^q+y=a^{q+1}\}$, $a \in \mathbb{F}_{q^2}$. 
\end{remark}

\section{Examples} 
Let $q>2$. 
We consider the curve $C \subset \mathbb{P}^2$ defined by 
$$ (x^{q^2}+x)^{q+1}+(y^{q^2}+y)^{q+1}+1=0.  $$
Let $X$ be the smooth projective model of $C$. 
This curve was investigated by Borges and the present author \cite{borges-fukasawa2}. 
For several properties of this curve, see \cite{borges-fukasawa2}. 
It is known that the set $\Delta$ of all outer Galois points on the line $Z=0$ coincides with $\{Z=0\}(\mathbb{F}_{q^2}) \setminus (C \cap \{Z=0\})$, namely, $r=q^2-q$ in the setting of Theorem \ref{decoding}. 
It was proved that the full automorphism group ${\rm Aut}(X)$ is generated by the Galois groups of all outer Galois points. 
Since the full automorphism group ${\rm Aut}(\mathcal{H})$ of $\mathcal{H}$ is linear, we can identify $\Delta$ with $G_0$. 
Let $P:=(\omega:1:0) \in C \cap \{Z=0\}$ with $\omega^{q+1}=-1$, and let $H$ be the stabilizer subgroup ${\rm Aut}(X)(P)$ of $P$.  
It is also known that $|{\rm Aut}(X)|=q^5(q^2-1)(q+1)$ and $|H|=q^5(q^2-1)$. 
The subgroup $K \subset H$ consisting of all automorphisms fixing all points on $Z=0$ is given by 
$$ \{(x, y) \mapsto (\zeta^i x+\alpha, \zeta^i y+\beta) \ | \ \alpha^{q^2}+\alpha=0, \beta^{q^2}+\beta=0, 0 \le i \le q\}, $$ 
of which the order is $q^4(q+1)$, where $\zeta$ is a primitive $(q+1)$-th root of unity. 
Let $(x_0, y_0)$ be a fixed point for some non-identity element of $K$. 
Since $\zeta^i x_0+\alpha=x_0$ for some $i \ge 1$ and $\alpha$, it follows that 
$$ x_0^{q^2}+x_0=(\zeta^i x_0+\alpha)^{q^2}+(\zeta^ix_0+\alpha)=\zeta^i(x_0^{q^2}+x_0), $$
namely, $x_0^{q^2}+x_0=0$. 
Similarly, $y_0^{q^2}+y_0=0$. 
Therefore, $(x_0, y_0) \not\in C$. 
Since the stabilizer subgroup of an outer Galois point is $q^5(q^2-1)(q+1)/(q^2-q)=q^4(q+1)^2$, any non-zero element of $H/K$ of order $q(q-1)$ does not fix any point of $\Delta$. 
This implies that $H$ acts on $\Delta$ transitively. 
Note that the code $\Phi(\mathcal{L}(D))$ has parameters
$$ [q^7-q^5, \ 3, \ q^7-q^5-q^3-q^2]_{q^4} $$
(see \cite{fukasawa3}). 
Since the dimension of $\Phi(\mathcal{L}(D))$ is three and $\mathcal{L}(D)=\langle 1, x, y \rangle$, we can take three non-collinear points contained in $S \setminus (S_{q^2-q} \cup \{Q_1, \ldots, Q_{q^2-q-1}\})$ as information positions. 
Since any non-identity element of the group $K$ does not fix any $\mathbb{F}_{q^4}$-rational point of $C$ in the affine plane $Z \ne 0$, it follows that $K$ acts on $S_i$ transitively for any $i$. 
Applying Theorem \ref{decoding} to this code, we have the following: 

\begin{proposition}
The set $H \setminus K$ is a $2$-PD set of size $q^7-2q^5-q^4$. 
\end{proposition}

\begin{remark} \label{explicit automorphisms} 
With the explicit list of automorphisms in \cite[Remark 3]{borges-fukasawa2} being used, it is inferred that the $2$-PD set $H \setminus K$ consists of the following automorphisms: 
\begin{itemize}
\item[(i)] $(x, y) \mapsto (\alpha^q x-\lambda(\alpha, \beta)\beta^q y+\delta, \beta x+\lambda(\alpha, \beta)\alpha y+\epsilon)$, where $\alpha, \beta \in \mathbb{F}_{q^2}\setminus \{0\}$, $\alpha^{q+1}+\beta^{q+1}=1$, $\lambda(\alpha, \beta)=(\alpha-\beta^q\omega^q)^{q-1}$, $\delta^{q^2}+\delta=0$ and $\epsilon^{q^2}+\epsilon=0$; 
\item[(ii)] $(x, y) \mapsto (\omega^2 \lambda' y+\delta, \lambda' x+\epsilon)$, where $\lambda'^{q+1}=1$, $\delta^{q^2}+\delta=0$, and $\epsilon^{q^2}+\epsilon=0$. 
\end{itemize} 
\end{remark}

\begin{example}
Let $q=3$. 
Then we have the curve $(x^9+x)^4+(y^9+y)^4+1=0$, and the code $\Phi(\mathcal{L}(D))$ with parameters
$$ [1944, \ 3, \ 1908]_{81}. $$
The number $r$ of outer Galois points on the line $Z=0$ is $q^2-q=6$.  
Let $P_1=(1:0:0)$ and $P_6=(0:1:0)$. 
For $a \in \mathbb{F}_{9}\setminus \{0\}$ with $a^{4}=1$, we take $P'_a=(1:a:0)$.  
Then $\{P'_a\}_a=\{P_2, P_3, P_4, P_5\}$. 
The set of all ramification points for $P'_a$ is also denoted by $S_{P'_a}$. 
For the function $y- a x$ coming from the projection from $P'_a$, 
$$ \frac{d (y-a x)}{d x}=-\frac{(x^9+x)^3}{(y^{9}+y)^3}-a. $$
Therefore, the ramification locus $S_{P'_a}$ is computed as: 
$$ (x^9+x)+a^3 (y^9+y)=0, \ 2(y^{9}+y)^4+1=0.  $$ 
Let $\mu$ satisfy $\mu^9+\mu=\omega$. 
We take $Q_1=(0:\mu:1)$, and $Q_a=(x_a, y_a)$ such that  
$$ y_a=1, \ x_a^9+x_a=a^3. $$
We can take three non-collinear points $Q_1', Q_2', Q_3' \in S \setminus (S_6 \cup \{Q_1\} \cup \{Q_a\}_a)$ as information positions. 
For example, we can take $Q_1'=(0:\mu+1:1)$, $Q_2'=(1:-1:1)$ and $Q_3'=(-1:-1:1)$. 
Let $b^{q+1}=-1$.   
We take an automorphism 
$$ \varphi_{a, b}:=(-a^3 b  x-(a+\omega^3)^2 b y, \   b x-(a+\omega^3)^2 a b y) $$
as in Remark \ref{explicit automorphisms} (i). 
Then $\varphi_{a, b}(0:1:0)=(1:a:0)=P'_a$, and 
$$ \varphi_{a, b}^{-1}=(-a b^3 x+b^3 y, \ -b^3(a^3+\omega)^2x-a^3 b^3(a^3+\omega)^2y).  $$
For $\delta, \epsilon$ with $\delta^9+\delta=0$,  $\epsilon^9+\epsilon=0$, considering the form of $\varphi_{a, b}^{-1}$, we define 
$$ \psi_{a, b, \delta, \epsilon}: (x, y) \mapsto (-a b^3 x+b^3 y+\delta, \ -b^3(a^3+\omega)^2x-a^3 b^3(a^3+\omega)^2y+\epsilon).  $$

Assume that $R_1, R_2 \in S$ are error positions. 
If $R_1, R_2 \in S_1$, then we can take an automorphism 
$$ f(x, y)=(\omega^2 y, x)$$
as in Remark \ref{explicit automorphisms} (ii) so that $f(R_1), f(R_2) \in S_6$. 
If $R_1, R_2 \in S_{P'_a}$, then $\varphi_{a, b}^{-1}(R_1), \varphi_{a, b}^{-1}(R_2) \in S_6$. 

If $R_1 \in S_1$ and $R_2=(x_0, y_0) \in S_a$, then we take 
$$ f(x, y)=(\omega^2 a (y_0^9+y_0)^3 y+(x_{-a^3 \omega^2}-\omega^2 a (y_0^9+y_0)^3 y_0, \ a(y_0^9+y_0)^3 x+(1-a(y_0^9+y_0)^3 x_0)) $$
so that $f(R_1) \in S_6$ and $f(R_2)=Q_{-a^3 \omega^2}$. 
If $R_1 \in S_1$ and $R_2=(x_0, y_0) \in S_6$, namely, $(x_0^9+x_0)^4+1=y_0^9+y_0=0$, then we take 
$$ f(x, y)=(-\omega^3(x_0^9+x_0)^3 y+\omega^3(x_0^9+x_0)^3 y_0, \ -\omega(x_0^9+x_0)^3 x+(\mu+\omega(x_0^9+x_0)^3x_0)) $$
so that $f(R_1) \in S_6$ and $f(R_2)=Q_1$. 

If $R_1 \in S_a$ and $R_2=(x_0, y_0) \in S_{6}$, namely, $(x_0^9+x_0)^4+1=y_0^q+y_0=0$, then we take 
\begin{eqnarray*}
b&=&-(a^3+\omega)^2(x_0^9+x_0), \\
\delta &=& x_{a'}-(-a b^3x_0+b^3 y_0), \\ 
\epsilon&=&1-(-b^3(a^3+\omega)^2x_0-a^3 b^3(a^3+\omega)^2y_0)
\end{eqnarray*}
for $\psi_{a, b, \delta, \epsilon}$ so that $\psi_{a, b, \delta, \epsilon}(R_1) \in S_6$ and $\psi_{a, b, \delta, \epsilon}(R_2)=Q_{a'}$, where $a'=-a^3(a^3+\omega)^2$.

Assume that $R_1 \in S_a$ and $R_2=(x_0, y_0) \in S_{a'}$, namely, $(x_0^9+x_0)+a'^3(y_0^9+y_0)=2(y_0^9+y_0)^4+1=0$. 
Since $a^4=1=a'^4$, it follows that $a'=-a$ or $a'^2=-a^2$. 
If $a'=-a$, then $\varphi_{a, b}^{-1}(1:a':0)=(1:0:0)=P_1$. 
We take 
\begin{eqnarray*}
b&=&a^3\omega^3(a^3+\omega)^2(y_0^9+y_0), \\
\delta &=& -(-a b^3x_0+b^3 y_0), \\ 
\epsilon&=&\mu-(-b^3(a^3+\omega)^2x_0-a^3 b^3(a^3+\omega)^2y_0)
\end{eqnarray*} 
so that $\psi_{a, b, \delta, \epsilon}(R_1) \in S_6$ and $\psi_{a, b, \delta, \epsilon}(R_2)=Q_{1}$. 
If $a'^2=-a^2$, then $\varphi_{a, b}^{-1}(1:a':0)=(1:(a^3+\omega)^2a'a^2)$. 
We take 
\begin{eqnarray*}
b&=&(a^3+\omega)^2(y_0^9+y_0)(a'-a)^3, \\
\delta &=& x_{a''}-(-a b^3x_0+b^3 y_0), \\ 
\epsilon&=&1-(-b^3(a^3+\omega)^2x_0-a^3 b^3(a^3+\omega)^2y_0)
\end{eqnarray*}
so that $\psi_{a, b, \delta, \epsilon}(R_1) \in S_6$ and $\psi_{a, b, \delta, \epsilon}(R_2)=Q_{a''}$, where $a''=(a^3+\omega)^2a' a^2$. 
\end{example} 

\begin{remark}
For $q=2$, it follows that $r=q^2-q=2$ and $\langle G_0 \rangle=\langle G_{P_1}, G_{P_2} \rangle=G_{P_1} \times G_{P_2} \ne {\rm Aut}(X)$. 
The assertion \cite[Theorem 1 (e)]{borges-fukasawa2} does not hold if $q=2$. 
In this case, we can take a $2$-PD set $H \setminus K$ for the group $H=\langle K, \eta\rangle$ with $\eta: (x, y) \mapsto (y, x)$, but $H \not\subset \langle G_0 \rangle$. 
\end{remark}

Next, we consider the curve $C \subset \mathbb{P}^2$ of degree $q^3-q^2$ defined by $D_1/D_2$, where 
$$ D_1=\left|  \begin{array}{ccc} x & x^q  & x^{q^3} \\ y & y^q & y^{q^3} \\ 1 & 1 & 1 \end{array} \right|, \  D_2=\left| \begin{array}{ccc} x & x^q & x^{q^2} \\ y & y^q & y^{q^2} \\ 1 & 1 & 1 \end{array} \right|. $$
Let $X$ be the smooth projective model of $C$, and let $\varphi: X \rightarrow C$ be the normalization. 
The curve $X$ is called the Dickson--Guralnick--Zieve curve. 
This curve was investigated by Borges \cite{borges}, and Giulietti, Korchm\'{a}ros, and Timpanella \cite{gkt}. 
For several properties of this curve, we refer the reader to \cite{borges, gkt}. 
The arrangement of Galois points was determined by Borges and the present author \cite{borges-fukasawa1}. 
It is known that the set $\Delta$ of all outer Galois points on the line $Z=0$ coincides with $\{Z=0\}(\mathbb{F}_{q})$, namely, $r=q+1$ in the setting of Theorem \ref{decoding}. 
Since $G_{P_i}$ is linear for any $i$, we can identify $\Delta$ with $G_0$. 
Let $P_1=(1:0:0)$, $P_2=(0:1:0)$ and let $\Delta=\{P_1, P_2, \ldots, P_{q+1}\}$. 
It is known that 
$$ G_{P_1}=\left\{\left(\begin{array}{ccc} \alpha & \beta & \gamma \\ 0 & 1 & 0 \\ 0 & 0 & 1 \end{array} \right) \ | \ \alpha \in \mathbb{F}_q\setminus \{0\}, \beta, \gamma \in \mathbb{F}_q \right\}. $$
Note that $\langle G_{P_1}, G_{P_2} \rangle=\langle G_{P_1}, \ldots, G_{P_{q+1}}\rangle$. 
Let $D$ be the divisor coming from $Z=0$. 
It is known that ${\rm Sing}(C)=\mathbb{P}^2(\mathbb{F}_{q^2})\setminus \mathbb{P}^2(\mathbb{F}_q)$, and that any fiber of a singular point for the normalization $\varphi$ consists of a unique point. 
Let $Q' \in X(\mathbb{F}_{q^2})$ be a point such that $\varphi(Q') \in {\rm Sing}(C) \cap \{Z \ne 0\}$. 
Then the orbit $S:=\langle G_0 \rangle \cdot Q'$ can be identified with $\mathbb{A}^2(\mathbb{F}_{q^2}) \setminus \mathbb{A}^2(\mathbb{F}_q)$. 
Therefore, $\# S=q^4-q^2$. 
On the other hand, the genus $g$ of $X$ is 
$$ \frac{1}{2}q(q-1)(q^3-2q-2)+1. $$
According to the well-known automorphism criterion (\cite[Proposition 2.3 (i)]{stichtenoth1}, \cite[Propsosition 8.2.3 (a)]{stichtenoth2}), there exists a natural homomorphism 
$$ \langle G_{P_1}, \ldots, G_{P_{q+1}}\rangle \rightarrow {\rm Aut}(\Phi(\mathcal{L}(D))). $$
For the injectivity, we need the condition 
$$ \#S > 2g+2 $$
if we use the injectivity part of Stichtenoth's criterion \cite[Proposition 2.3 (ii)]{stichtenoth1}, \cite[Proposition 8.2.3 (b)]{stichtenoth2}. 
A construction introduced in \cite{fukasawa3} does not require this condition. 
More precisely, we have the following. 

\begin{theorem} \label{dgz curve}
Let $q>2$, and let $D_0=\sum_{R \in {\rm supp}(D)}R$, namely, $D=q D_0$.  
Then, for any $m$ with $1 \le m <q^2+q$, the length $\#S$ of the code $\Phi(\mathcal{L}(m D_0)))$ satisfies 
$$ \#S  < 2g+2, $$
and the natural homomorphism 
$$ \langle G_{P_1}, \ldots, G_{P_{q+1}}\rangle \rightarrow {\rm Aut}(\Phi(\mathcal{L}(m D_0)))$$
is injective. 
\end{theorem}

Let $H:=\langle G_0 \rangle$ and let 
$$ K:=\{(x, y) \mapsto (\alpha x+\beta, \alpha y+\gamma) \ | \ \alpha \in \mathbb{F}_q\setminus \{0\}, \beta, \gamma \in \mathbb{F}_q\}. $$
Note that $|K|=q^2(q-1)$. 
Since $H/K$ acts on $\Delta=\{Z=0\}(\mathbb{F}_q)$ transitively, it follows that 
$$ |H|=q(q-1)(q+1)|K|=q^3(q-1)^2(q+1). $$
To the best of the author's knowledge, the following is open.

\begin{question}
What is the dimension of $\mathcal{L}(D)$? 
Is it three?
\end{question}

Therefore, we consider a subcode $\Phi(\langle 1, x, y \rangle)$. 
It is not difficult to confirm that $G_{P_1}$ and $G_{P_2}$ act on the linear space $\langle 1, x, y \rangle$, namely, $\langle G_0 \rangle$ acts on this space. 
The code $\Phi(\langle 1, x, y \rangle)$ has parameters
$$ [q^4-q^2, \ 3, \ q^4-2q^2]_{q^2}. $$
Since the dimension of $\langle 1, x, y \rangle$ is three, we can take three non-collinear points contained in $S \setminus (S_{q+1} \cup \{Q_1, \ldots, Q_{q}\})$ as information positions. 
Since any non-identity element of $K$ fixes only $\mathbb{F}_q$-points in the affine plane $Z \ne 0$, it follows that $K$ acts on $S_i$ transitively for any $i$. 
Applying Theorem \ref{decoding} to this code, we have the following: 

\begin{proposition} 
There exists an injective homomorphism 
$$ \langle G_0 \rangle \hookrightarrow {\rm Aut}(\Phi(\langle 1, x, y \rangle)), $$
and the set $H \setminus K$ is a $2$-PD set of size $q^2(q-1)(q^3-q-1)$. 
\end{proposition}

\begin{remark}
It is inferred that the $2$-PD set $H \setminus K$ consists of the following automorphisms: 
$$(x, y) \mapsto (\alpha x+ \beta y+\delta, \ \alpha' x+\beta' y+\delta'), $$
where $\alpha, \beta, \delta, \alpha', \beta', \delta' \in \mathbb{F}_q$, $\alpha \beta'-\alpha'\beta \ne 0$ and $(\beta, \alpha', \beta') \ne (0, 0, \alpha)$. 
\end{remark}

\

\begin{center} {\bf Acknowledgements} \end{center} 
The author used Microsoft Copilot as a conversational assistant for mathematical discussions and English language editing. All mathematical results and arguments presented in this paper were independently verified by the author.

\end{document}